\documentclass[aps,pre,reprint,superscriptaddress,amsmath,amssymb,longbibliography,floatfix]{revtex4-2}

\usepackage{graphicx}
\usepackage{dcolumn}
\usepackage{bm}
\usepackage[colorlinks=true,allcolors=blue]{hyperref}

\begin{document}

\title{Order-to-disorder crossover in stacks of sequentially deposited tortuous rods}

\author{Emerson M. Alves}
\affiliation{Laborat\'orio de F\'isica Computacional Aplicada, Universidade Regional do Cariri, Avenida Le\~ao Sampaio 107, Tri\^angulo, 63041-235 Juazeiro do Norte, CE, Brazil}
\author{Juliana M. L. Rangel}
\affiliation{Departamento de Biologia, Universidade Regional do Cariri, Rua Coronel Ant\^onio Luiz 1161, Pimenta, 63105-000 Crato, CE, Brazil}
\author{Apiano F. Morais}
\email{Contact author: apiano.morais@urca.br}
\affiliation{Laborat\'orio de F\'isica Computacional Aplicada, Universidade Regional do Cariri, Avenida Le\~ao Sampaio 107, Tri\^angulo, 63041-235 Juazeiro do Norte, CE, Brazil}

\date{\today}

\begin{abstract}
Rods deposited one at a time under gravity, lying along a common direction, form ordered stacks whose cross-section resembles a packing of disks, as in hand-built stacks of logs and firewood. We study how this order is lost when the rods are tortuous, using rigid-body simulations of the sequential deposition of rods generated as random walks with tortuosity $\tau$ (the ratio of their length to their end-to-end distance) between 1 and 1.3 and slenderness $S/D$ from 5 to 50. Straight rods pack with a solid fraction $f \approx 0.63$--0.71. A tortuosity excess $\tau - 1$ of $2\times10^{-4}$ lowers $f$ by 4 to 6\%, and one of $2\times10^{-5}$ still lowers it measurably: we find no threshold below which the order survives. Whether the slenderness is changed through the diameter or through the length of the rods, and in boxes 3 to 40 diameters wide, the relative drop of $f$ collapses onto a single function of $x = (S/D)\sqrt{\tau - 1}$, the lateral excursion of the rod axis compared with its diameter: 455 of the 456 tortuous conditions lie within 0.04 of one empirical curve. The drop grows linearly, as $0.28\,x$, from the smallest $x$ simulated, about 0.05, and beyond $x \approx 1$ the remaining fraction of solid decays as a stretched exponential, $\exp(-0.29\,x^{0.55})$. The rods remain aligned; what is lost is the line contact between neighbors. Already at $\tau - 1 = 2\times10^{-5}$ each line contact breaks into point contacts, and the number of contacts per rod jumps from about 5 to 6.3--7.3; it then stays nearly constant while $f$ falls by half. At large $x$ the solid fraction of the interior of the stacks, 15 to 40\% below $f$, times $S/D$ approaches half the measured number of contacts, as in the random contact equation of Philipse. A boundary-layer law with wall and height lengths proportional to the rod length, and a wall length of at least 0.3 diameters, describes 315 simulated boxes with a root-mean-square error of 1.2\% and converts all results to unbounded stacks.
\end{abstract}

\maketitle

\section{Introduction}
\label{sec:intro}

Elongated particles pack loosely. For randomly oriented rods of length $L$ and diameter $D$, the packing fraction falls as $\phi \approx \langle c \rangle\,D/L$ when $L/D \gg 1$, a result that Philipse derived from the excluded volume of uncorrelated rod--rod contacts, with $\langle c \rangle$, half the mean number of contacts per rod, close to 5.4 \cite{Philipse1996,*Philipse1996corr}. The random contact equation and its extension to short spherocylinders \cite{Williams2003} describe experiments with poured rods and fibers \cite{Milewski1978,Nardin1985,Parkhouse1995,Desmond2006,Blouwolff2006} and simulations of random rod packings \cite{Williams2003,Wouterse2007,Wouterse2009,Zhao2012,Meng2016}, and the number of contacts per particle has been measured \cite{Blouwolff2006,Wouterse2009}, counted from the mechanical constraints \cite{Donev2004} and predicted by mean-field theory \cite{Baule2013}.

Random packings require that the orientations of neighboring rods be uncorrelated. Packings built under gravity are often not random. In the sequential deposition of disks and spheres, each particle rolls into a stable pocket of the surface below it, and disks form ordered domains \cite{Visscher1972,Coelho1997}. Elongated particles deposited under gravity lie down \cite{Villarruel2000,Stokely2003,Hidalgo2010}, and Donev \textit{et al.} note that packings dominated by gravity are much looser than jammed ones and show orientational order \cite{Donev2004}. In the limit of perfect alignment, a deposit of rods is a deposit of their cross-sections, a two-dimensional packing of disks, whose random close packing is near 0.82 and which tends to order \cite{Berryman1983,Visscher1972}. Stacks of logs and firewood built by hand are packings of this kind: the largest conversion factors cited for stacked wood, 0.786 and 0.906 for square and inclined (hexagonal) stacking \cite{deMiguel2023revisao}, are the packing fractions of disks in square and hexagonal arrays, $\pi/4$ and $\pi/(2\sqrt{3})$. These factors convert the stacked volume, by which wood and firewood are traded, into solid volume.

Real rods are not straight, and many of the elongated objects that pack are tortuous. In model polymers, the angle between successive bonds controls the density at which the chains jam: freely jointed chains of spheres jam at the density of the spheres themselves \cite{Karayiannis2008}, whereas freely rotating chains jam at densities that are lowest for rodlike chains and increase with the bond angle \cite{Hoy2017}, and granular chains pack more loosely the longer they are \cite{Zou2009}. In a ponytail, a bundle of nearly aligned fibers, the random intrinsic curvature of the hairs gives rise to the pressure that swells the bundle \cite{Goldstein2012}, the wavy fibers of composites are modeled as random walks \cite{Altendorf2011}, and bird nests are packings of filaments \cite{Weiner2020}. When particles are bent, the packing depends on how it is made. In isotropic packings generated without gravity, curved spherocylinders pack up to about 15\% denser than straight ones of the same length, because bending lowers their excluded volume \cite{Meng2012curvos}, and in discrete-element deposition with random azimuths curvature slightly increases the density of fibers \cite{Nan2014}. In two-dimensional deposits of aligned particles, in contrast, curvature lowers the density, because it breaks the alignment and the clusters of side-by-side particles \cite{Lu2016curvos}. Local order in rod packings disappears with a small deformation of the particle \cite{Meng2018}, and the curvature of rigid rods frustrates their ordering and favors jamming \cite{Hackney2025}. Particles that are strongly non-convex entangle \cite{Gravish2012,Jung2025}. How much tortuosity is needed to destroy the order of aligned rods, and what controls the passage from an ordered stack to a random packing, have not been established.

Here we answer these questions with rigid-body simulations of the sequential deposition of tortuous rods. The rods are rigid random walks, frozen conformations of a freely rotating chain, with a prescribed tortuosity $\tau = S/L$, the ratio between their length $S$ measured along the axis and their end-to-end distance $L$, and they are deposited one at a time, lying along the depth of a box, at the lowest available position. We vary $\tau$ from 1 to 1.3 and the slenderness $S/D$ from 5 to 50. We find that the ordered packing of straight rods has no stability margin: the smallest tortuosity studied, $\tau - 1 = 2\times10^{-5}$, already lowers the solid fraction, and the loss is controlled by the lateral excursion of the axis compared with the diameter, $x = (S/D)\sqrt{\tau - 1}$. The rods stay aligned while their line contacts break into point contacts, and at large $x$ the interior of the stacks approaches a random contact packing. We focus on the physics of the packing and give lengths in units of the length or the diameter of the rods; the consequences for stacked wood are discussed in Sec.~\ref{sec:discussao}.

\section{Model and methods}
\label{sec:metodos}

\subsection{Tortuous rods}
\label{sec:gerador}

\begin{figure*}[tbp]
    \centering
    \includegraphics[width=\textwidth]{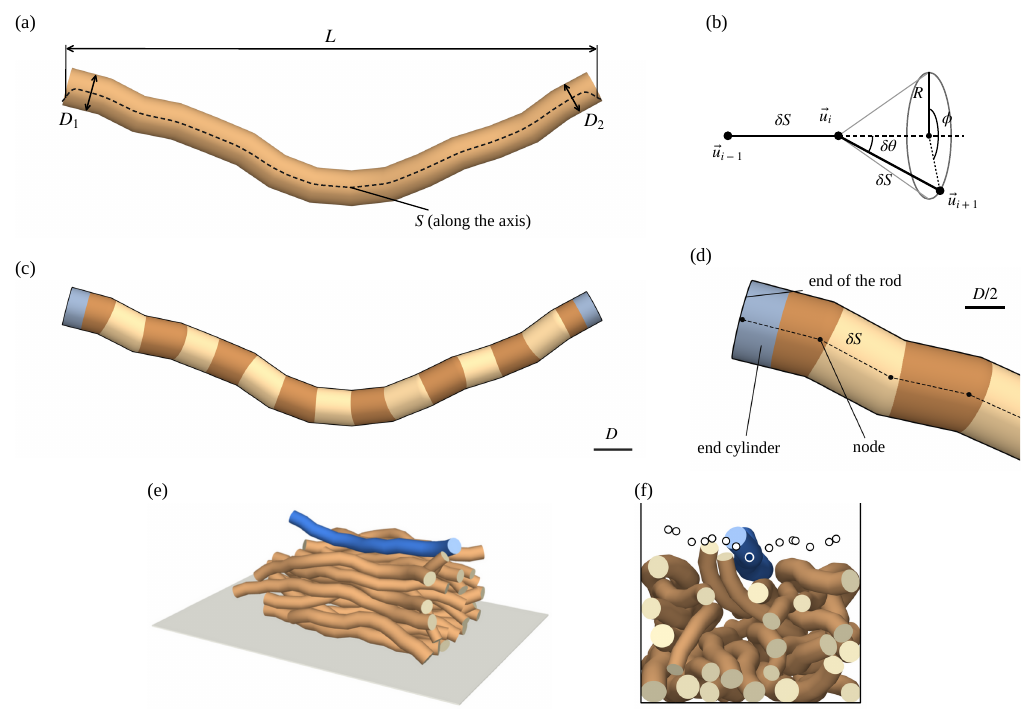}
    \caption{Model. (a) A rod: length $S$ along its axis (dashed), end-to-end distance $L$ and end diameters $D_1$ and $D_2$; the tortuosity is $\tau = S/L$. (b) Construction of the random walk (not to scale): each segment of length $\delta S$ deviates from the previous one by the fixed angle $\delta\theta$, and the new node $\vec{u}_{i+1}$ lies on a circle of radius $R = \delta S\sin\delta\theta$ at a random angle $\phi$. (c) Representation of the same rod in the physics engine: one capsule per segment, with the mean radius of the segment, and a cylinder with flat faces at each end (blue-gray); bar: $D$. (d) Thick end in detail: the end capsule is shortened by its radius $r$, and a cylinder of radius and length $r$ closes the end; dashed line and dots: axis and nodes of the walk. (e) Deposition of a stack ($\tau = 1.10$, $S/D = 15$) after 25 rods, with the next rod (blue) at its release position. (f) Front view of the box ($W = 10D$) at the same stage: the next rod is lowered at 15 positions across the width until it touches the stack; circles mark the center of the rod at the release height above each contact, and the rod is released at the lowest position (filled circle).}
    \label{fig:modelo}
\end{figure*}

Each rod is a three-dimensional random walk of $N$ segments of fixed length $\delta S = S/N$ (Figs.~\ref{fig:modelo}(a) and \ref{fig:modelo}(b)). Each segment is deflected by a fixed angle $\delta\theta$ from the previous one and rotated about it by an angle drawn uniformly in $[0, 2\pi)$, so that the walk is a freely rotating chain, with $\langle \hat{t}_i\cdot\hat{t}_j\rangle = \cos^{|i-j|}\delta\theta$ for the directions of segments $i$ and $j$ \cite{Rubinstein2003}. The tortuosity is
\begin{equation}
    \tau = \frac{S}{L} \geq 1 ,
    \label{eq:tortuosidade}
\end{equation}
where $L$ is the distance between the ends of the walk. Because the mean tortuosity produced by a given $\delta\theta$ grows with $N$, the angle was calibrated numerically, $\delta\theta(\tau, N)$, for each $N$ (Appendix~\ref{app:caminhante}); all campaigns used segments 10~cm long, one fifteenth of the reference length, so that a rod of length $S$ has $N = \mathrm{round}(S/10~\mathrm{cm})$ segments: 8 to 22 at the reference length, about 10 and 20 for the rods of the scale campaign, and about 5 and 30 for rods $\bar{S}_{\mathrm{ref}}/3$ and $2\bar{S}_{\mathrm{ref}}$ long. The tortuosities of individual rods scatter around the prescribed mean, and each stack is characterized by the actual mean tortuosity of its rods.

The cross-sections are circular, with a diameter that decreases linearly from $D_1$ at the thick end to $D_2$ at the thin end; the taper is set by the allometry coefficient $A = (D_1 - D_2)/S$, drawn uniformly between 0.005 and 0.015. Lengths and base diameters are drawn from normal distributions with the same coefficient of variation, CV = 10\% unless stated otherwise, truncated at three standard deviations and to $0.53 \leq S/\bar{S} \leq 1.47$. Below, lengths are given in units of $\bar{S}$ or of the diameter $D$ defined next; the simulations used a reference mean length $\bar{S}_{\mathrm{ref}} = 150$~cm (50 to 300~cm in the campaigns that vary the length). The slenderness $S/D$ of a set of rods is the ratio between their mean length $\bar{S}$ and their mean base diameter $D$. The volume of a rod is that of a truncated cone of length $S$, which remains exact for a curved rod as long as its local radius of curvature exceeds its radius \cite{Goodman1969}.

\subsection{Rigid-body dynamics and contacts}
\label{sec:contato}

The deposition was simulated with the MuJoCo rigid-body engine \cite{Todorov2012}, in centimeters, grams and seconds, with gravity $g = 981$~cm~s$^{-2}$. Each rod is a single rigid body made of $N$ capsules, one per segment of the walk, each with the mean radius of its segment (Figs.~\ref{fig:modelo}(c) and \ref{fig:modelo}(d)); a straight rod ($\tau = 1$) is built in the same way, which keeps its taper. The two end capsules are shortened by their radius, and each end is closed by a cylinder with flat faces, so that the simulated rod has the length $S$ and the flat ends of a cut piece. The capsules and cylinders of a rod do not interact with each other. The chain of convex primitives preserves the non-convex shape of the rod: the convex hull of a tortuous rod, which rigid-body engines would use for a mesh, would fill its bends. Contacts between capsules are computed from the closest points of their axes; contacts of the end cylinders use the general algorithm of the engine for convex shapes. Contact forces follow the soft-constraint model of MuJoCo, with a time constant of 4~ms and critical damping, and Coulomb friction with $\mu = 0.6$ on an elliptic cone. This value lies near the upper end of the static coefficients measured between wood surfaces, about 0.1 to 0.8 \cite{McKenzie1968,Aira2014,VillarGarcia2022}, and is the value used in discrete-element simulations of fibers \cite{Nan2014} and of log stacks \cite{deMiguel2022software}; its effect is tested below. The equations of motion are integrated with a time step of 2~ms, and the density of the rods is 0.8~g~cm$^{-3}$. Physics engines designed for robotics trade speed for accuracy in different ways; in a comparison of five engines, MuJoCo was the most consistent \cite{Erez2015}, and game engines have reproduced the peak friction angle of granular assemblies in shear tests \cite{Izadi2018}. In the stacks of the transition and onset campaigns, the largest overlap between two bodies was below $0.007D$.

\subsection{Sequential deposition}
\label{sec:deposicao}

The rods are deposited one at a time into a box with rigid walls and floor, with inner width $W = 2\bar{S}/3$ unless stated otherwise (Figs.~\ref{fig:modelo}(e) and \ref{fig:modelo}(f)). The depth of the box is the largest extent of the rods of the batch along it plus $0.013\,\bar{S}$. Each rod enters lying horizontally, with its end-to-end axis along the depth within a random yaw of $\pm5^\circ$, a random sense (thick end toward the back wall or toward the front) and a random roll about its axis, and with its farthest point $0.002\,\bar{S}$ from the back wall. Fifteen candidate positions are spread over the width, each shifted at random by up to half their spacing. At each candidate, the rod is lowered as a whole until it touches the stack or the floor, and the release height is $\bar{S}/150$ above that position ($0.1D$ for $S/D = 15$). The rod is released at rest at the lowest candidate (at random among those within $\bar{S}/150$ of the lowest) and settles under gravity and contact forces. The next rod is released when all linear velocities are below $10^{-2}\sqrt{gD}$ and all angular velocities below $10^{-2}\sqrt{g/D}$, at least $2\sqrt{D/g}$ after the release, or after $40\sqrt{D/g}$ (values for $S/D = 15$; the thresholds are the same in all campaigns). Deposition stops when the mean height of the stack reaches a target value, $2\bar{S}/3$ unless stated otherwise; we call the box $2\bar{S}/3$ wide filled to a mean height of $2\bar{S}/3$ the reference box. This protocol mimics a stack built by hand, in which each piece is laid along the stack, without sorting, into the lowest gap. Aligned release, rather than the box, is what orders the stack of straight rods: the walls at the ends of the rods do not prevent rotations in the horizontal plane, and the side walls would block only rotations larger than about $35^\circ$.

\subsection{Solid fraction and finite-size correction}
\label{sec:medidas}

The apparent volume of a stack is $W P H$, where $P$ is the extent of the rods along the depth, measured between the flat end faces of the outermost rods, and $H$ is the mean height of the top surface, the average of a height map obtained by casting vertical rays on a square grid of spacing $\bar{S}/60$ over $W \times P$. The solid fraction is
\begin{equation}
    f = \frac{\sum_k V_k}{W P H} ,
    \label{eq:fracao}
\end{equation}
where $V_k$ is the volume of rod $k$. The maximum height of a stack is set by a few protruding rods, and a fraction based on it is noisier; we use the mean height throughout. We also use the solid fraction of the interior of a stack, $\phi_{\mathrm{int}}$: the fraction of the volume between the heights $0.3H$ and $0.7H$, over the central third of the width and the whole depth, that the rods occupy. Like the profiles of Sec.~\ref{sec:paredes}, it is computed from the saved positions of the rods, with each segment cut into ten disks whose volume is spread over slabs $0.1D$ thick.

The walls and the free surface disturb the packing near them. We describe the dependence of $f$ on the width and height of the stack by a boundary-layer form \cite{Desmond2009,Freeman2019},
\begin{equation}
    f = f_\infty\left(1 - \frac{a}{W} + \frac{c}{H}\right) ,
    \label{eq:tamanho}
\end{equation}
where $f_\infty$ is the solid fraction of an unbounded stack and the lengths $a$ and $c$ measure the net effects of the side walls and of the height (the floor and the rough top surface). For tortuous rods, $a$ and $c$ were taken proportional to the mean length of the rods, as supported by the scale campaign (Sec.~\ref{sec:paredes}),
\begin{equation}
    \frac{a}{\bar{S}} = a_1(\tau - 1)^{p_a} , \qquad \frac{c}{\bar{S}} = \beta \ln\!\left[\frac{(S/D)_0}{S/D}\right](\tau - 1)^{p_c} ,
    \label{eq:ac}
\end{equation}
and constant ratios $a_0 = a/\bar{S}$ and $c_0 = c/\bar{S}$ were used for straight rods; in addition, the wall length is never shorter than $a_D D$ (Sec.~\ref{sec:paredes}). Equations~\eqref{eq:tamanho} and \eqref{eq:ac} were fitted by weighted least squares to the condition means of all the box campaigns (size, scale, boxes, wide boxes and complements; 315 boxes, Table~\ref{tab:campanhas}), with $H$ the mean height of each box and one $f_\infty$ for each combination of $\bar{S}$, $D$ and $\tau$; the fitted parameters are listed in Table~S3 of the Supplemental Material \cite{SM}. Where Eq.~\eqref{eq:ac} gives lengths shorter than those of straight rods (for $a$, below $\tau - 1 \approx 0.001$), the straight-rod values are used. All solid fractions reported below, except $\phi_{\mathrm{int}}$, are those of unbounded stacks, $f_\infty = f/(1 - a/W + c/H)$, computed stack by stack with the width and mean height of each stack, and the relative drop $r = 1 - f_\infty/f_{\infty,\mathrm{straight}}$ compares rods with straight rods of the same length and diameter.

\subsection{Simulation campaigns}
\label{sec:campanhas}

Table~\ref{tab:campanhas} lists the campaigns. The transition campaign, made for this work, fills the range $1 < \tau < 1.025$, in which earlier campaigns had no data, with tortuosity excesses from $2\times10^{-4}$ to $0.3$ for $S/D = 10$ and 15. The onset campaign extends it down to $\tau - 1 = 2\times10^{-5}$ and adds $S/D = 20$; it was run with a later version of the simulator, with the same physics and protocol, which also saves the active contacts and their forces. Run with the same random seeds, the later version reproduces exactly (same number of rods, mean tortuosity and solid fraction) the 80 stacks of four conditions of the transition campaign ($S/D = 15$; $\tau$ = 1, 1.0002, 1.025 and 1.05), so the straight-rod references of the transition campaign also serve the later campaigns. The length, slenderness, box, wide-box, complement, large-stack and taper and yaw campaigns were all run with this later version. The length campaign changes the slenderness through the length of the rods at a fixed diameter, from $S/D = 5$ to 30, in boxes whose width and mean height are fixed in units of the diameter, $W = H = 10D$ (the reference box for $S/D = 15$); it also includes $S/D = 5$ reached at the reference length with a diameter three times larger. The slenderness campaign adds $S/D$ = 7.5 and 25 by both routes ($D$ = 10~cm with $S$ = 75 and 250~cm; $S = \bar{S}_{\mathrm{ref}}$ with $D$ = 20 and 6~cm) and $S/D = 30$ at the reference length ($D = 5$~cm), with $\tau$ = 1, 1.0002, 1.025 and 1.05, in the boxes of the length campaign. The box, wide-box and complement campaigns change the width of the box at a fixed height of $10D$ (Sec.~\ref{sec:paredes}); the complement campaign also adds 20 stacks to 16 conditions of the transition, onset and length campaigns for the conductance of Sec.~\ref{sec:discussao}. The large-stack campaign doubles the width and the height of the reference box for $S/D = 15$. The taper and yaw campaign repeats the first ten stacks of each straight-rod condition of the length campaign, with the same seeds, without the taper, without the yaw or without both (Sec.~\ref{sec:transicao}).

The tortuosity, diameter, size, scale and sensitivity campaigns used an earlier version of the simulator with the same physics and protocol; for the five tortuosities common to both, the transition campaign differs from the tortuosity campaign by $-1.2$ to $+0.8\%$ ($|z| \leq 1.9$). The diameter, size, scale and sensitivity campaigns differ in one respect: their taper was set relative to the thick end, with $(D_1 - D_2)/D_1$ drawn between 0.075 and 0.225, the range of $AS/D$ for the reference rods, so that the relative change of diameter along a rod is the same at every $S/D$, whereas with a fixed $A$ it grows in proportion to $S/D$.

Each condition was replicated with independent stacks until the half-width of the 95\% confidence interval of the mean of $f$ fell below 0.005, within the minimum and maximum numbers of stacks given in Table~\ref{tab:campanhas}. Every stack has its own random seed, and the final positions of the rods were saved for the structural analysis.

\begin{table}[tbp]
\caption{Simulation campaigns. All use CV = 10\%, $\mu = 0.6$ and the protocol of Sec.~\ref{sec:deposicao} in the reference box, $2\bar{S}/3$ wide and filled to a mean height of $2\bar{S}/3$, except where Table~S1 of the Supplemental Material \cite{SM} notes otherwise; that table lists the values of $\tau$ and the boxes of each campaign.}
\label{tab:campanhas}
\begin{ruledtabular}
\begin{tabular}{lcccc}
Campaign & $\tau$ & $S/D$ & Stacks & Conditions \\
\colrule
Transition & 12 values & 15, 10 & 20--30 & 24 \\
Tortuosity & 11 values & 15 & 30--400 & 44 \\
Diameter & 7 values & 10--50 & 10--400 & 49 \\
Size & 6 values & 30, 15, 10 & 10--200 & 153 \\
Scale & 3 values & 15, 10 & 10--200 & 90 \\
Sensitivity & 6 values & 15 & 10--200 & 162 \\
Onset & 8 values & 20, 15, 10 & 20--30 & 12 \\
Length & 6 values & 5--30 & 20--30 & 26 \\
Slenderness & 4 values & 7.5, 25, 30 & 20--30 & 20 \\
Boxes & 4 values & 20, 15, 10 & 10--20 & 22 \\
Wide boxes & 3 values & 5, 30 & 10 & 26 \\
Complements & 8 values & 5--30 & 10--20 & 28 \\
Large stacks & 3 values & 15 & 10 & 3 \\
Taper and yaw & 1 value & 5--30 & 10 & 15 \\
\end{tabular}
\end{ruledtabular}
\end{table}

\subsection{Structure and contacts}
\label{sec:metodos_estrutura}

To characterize the order of the stacks, each stack of the transition and onset campaigns was cut by four planes perpendicular to the depth, at distances of $0.13\bar{S}$, $0.27\bar{S}$, $0.40\bar{S}$ and $0.53\bar{S}$ from the back wall. Each rod axis that crosses a plane gives a disk with the local radius. Disks closer than one diameter to the side walls, the floor or the mean height were discarded, and $D$ is twice the median radius of the stack. For each stack we measured the alignment of the rods with the depth, $S_y = \langle P_2(\cos\theta_y)\rangle$ for their end-to-end axes, their tilt, the number of neighbors whose surfaces are closer than $0.01D$ and $0.05D$, the median gap to the nearest neighbor and the hexagonal bond order $\psi_6$ \cite{Steinhardt1983} computed with Voronoi neighbors.

The contacts were obtained from MuJoCo itself. Each saved stack was rebuilt with the collision geometry of the simulator at the saved positions, and the collision detection and the constraint solver of the engine gave the contact points, normals and forces. The stacks of the onset campaign, whose simulator saves the active contacts at the end of the deposition, allow a direct test. Rebuilt with the same version of MuJoCo (4.0.1) on another computer, their 255 stacks had 83\,565 pairs of touching bodies, against 83\,591 saved; the 31 rebuilt and 57 saved pairs without a counterpart carried less than 0.05\% of the normal force of a stack. The normal force of each pair of rods agreed with the saved one within 0.6\% (median over the stacks of the median difference; 90\% of the pairs within 2.8\%), and the saved forces balance the weight of each rod within a median of 0.02\%. The network measures of the rebuilt stacks differ from those obtained with the saved contacts by at most 0.012 contacts per rod. We used the saved contacts wherever the simulator saved them (onset, length, slenderness, wide-box, complement and large-stack campaigns) and rebuilt the stacks of the transition and box campaigns. Contact points between the same two rods closer than 1.5 segment lengths (about $0.1\bar{S}$) along the rods were merged into one contact, and the contact network was built with the rods as nodes. Statistics were taken over the bulk of each stack, the rods that touch neither the floor nor the side walls and whose centers lie at least one diameter below the mean height. We measured the number of contacts per rod $Z$, the number of distinct neighbors $k$, the number of contact points per contact, the clustering coefficient, compared with networks rewired at fixed degrees, and the degree assortativity.

\section{Results}
\label{sec:resultados}

\subsection{\texorpdfstring{Loss of order near $\tau = 1$}{Loss of order near tau = 1}}
\label{sec:transicao}

\begin{figure*}[tbp]
    \centering
    \includegraphics[width=\textwidth]{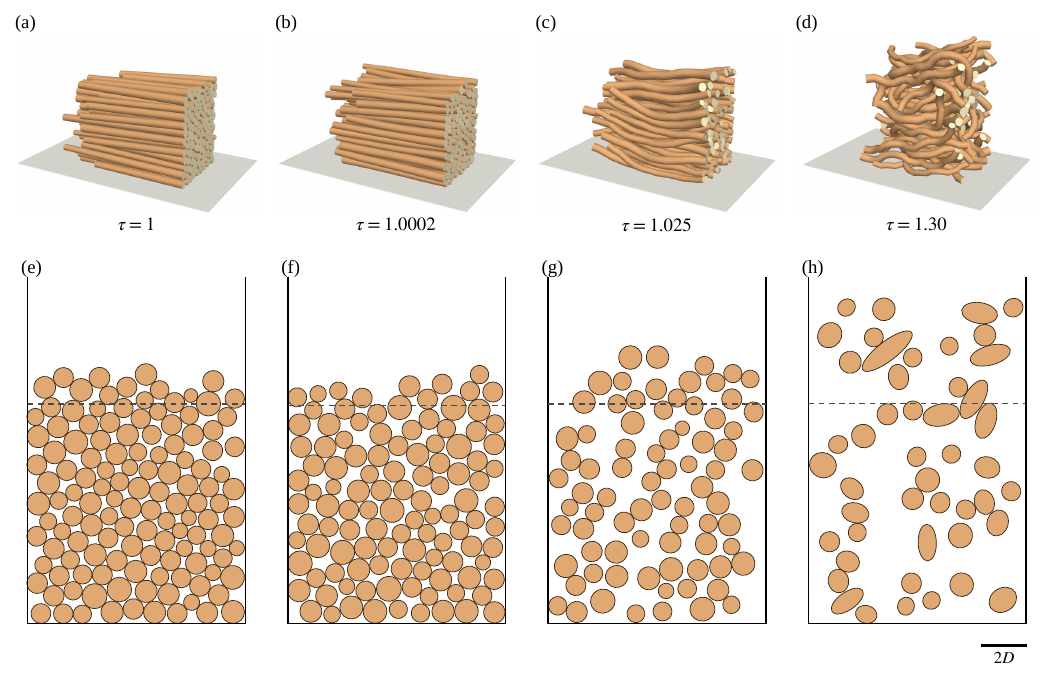}
    \caption{Simulated stacks of the transition campaign ($S/D = 15$, CV = 10\%, reference box; for each tortuosity, the stack whose solid fraction is closest to the mean of its condition). (a)--(d) Stacks for mean tortuosities $\tau$ = 1, 1.0002, 1.025 and 1.30, one value per stack; the walls are not shown. In every stack the rods differ in length and diameter (CV = 10\%) and are tapered, so that the disks of a cross-section differ in size. (e)--(h) Cross-sections of the same stacks at mid-depth; dashed line: mean height; bar: $2D$.}
    \label{fig:pilhas}
\end{figure*}

Straight rods settle side by side in nearly ordered layers, and a cross-section of the stack shows disks in contact, disturbed only by the dispersion of diameters (Figs.~\ref{fig:pilhas}(a) and \ref{fig:pilhas}(e)). Unbounded stacks of straight rods have $f_\infty$ = 0.666, 0.680 and 0.702 for $S/D$ = 20, 15 and 10. The dispersion of sizes matters for this order: in the reference box, with identical rods, $f = 0.748$, and with CV = 5, 10 and 15\%, $f$ = 0.719, 0.684 and 0.652 ($S/D = 15$), because rods of different diameters cannot form regular layers. For tortuous rods the dispersion hardly matters (changes of at most 0.020 at $\tau = 1.025$ and 0.009 for $\tau \geq 1.10$).

The ordered packing has no stability margin. In the transition campaign, the smallest tortuosity, $\tau - 1 = 1.9\times10^{-4}$, lowers $f_\infty$ to 0.636 ($-6.4\%$) for $S/D = 15$ and to 0.674 ($-3.9\%$) for $S/D = 10$, and $f_\infty$ keeps falling, without a plateau, to 0.287 and 0.359 at $\tau = 1.30$. The onset campaign goes eight times closer to $\tau = 1$: at $\tau - 1 = 2.4\times10^{-5}$, $f_\infty$ is still $1.6 \pm 0.4\%$ below the value for straight rods for $S/D = 15$ ($z = 3.7$) and $0.9 \pm 0.5\%$ below it for $S/D = 10$ ($z = 1.8$; standard errors). At every tortuosity, rods with $S/D = 20$ lose more than rods with $S/D = 15$, and these more than rods with $S/D = 10$.

\begin{figure}[tbp]
    \centering
    \includegraphics[width=\columnwidth]{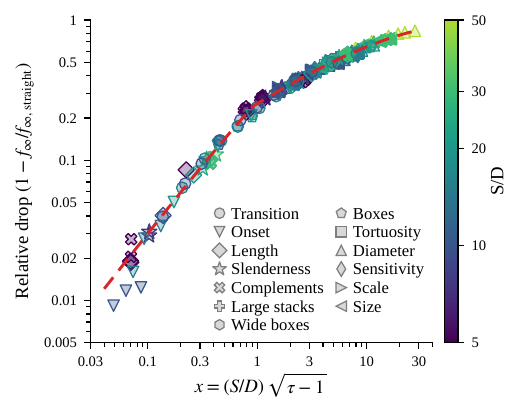}
    \caption{Loss of order with tortuosity in all the campaigns: relative drop $r = 1 - f_\infty/f_{\infty,\mathrm{straight}}$ against $x = (S/D)\sqrt{\tau - 1}$ for the 456 tortuous conditions (12\,873 stacks with CV = 10\%, converted to unbounded stacks; of the sensitivity campaign, only the variants that change the box or the length of the rods). Each symbol is one condition in one box (mean of 10 to 200 stacks); color: $S/D$; shape: campaign (Table~\ref{tab:campanhas}); red dashed line: empirical master curve, Eq.~\eqref{eq:mestra}. The straight-rod value is that of the same box or, where a campaign has no straight rods in that box, that of the same rods in other boxes (wide boxes), in the campaign of origin (onset, complement repeats) or in the earlier campaigns at the same $S/D$ (size, scale). The 95\% confidence intervals of $r$, 0.003 to 0.031 (median 0.008), are left out.}
    \label{fig:transicao}
\end{figure}

The three slenderness ratios collapse onto one curve when the relative drop $r$ is plotted against
\begin{equation}
    x = \frac{S}{D}\sqrt{\tau - 1}
    \label{eq:x}
\end{equation}
(Fig.~\ref{fig:transicao}). The relative drop for $S/D = 20$ differs from the curve of $S/D = 15$ by $-0.011$ to $+0.007$ for $0.17 \leq x \leq 4.4$. For $S/D = 10$ it lies 0.004 to 0.016 above that curve for $0.45 \leq x \leq 2.3$ (an exponent of 0.60 instead of 1/2 would bring the two together up to $r \approx 0.4$, where the mean $\chi^2$ per point is 2.8 with 1/2). This offset depends on the wall correction of the straight rods, which for $S/D = 10$ is set by the minimum wall length (Sec.~\ref{sec:paredes}): with wall lengths proportional to the rod length alone, it stays below 0.008 and the free exponent is 0.52. At small $x$ the drop is linear, $r = (0.284 \pm 0.005)\,x$ (weighted fit through the origin to the 17 conditions with $x \leq 0.75$; the error is scaled by the square root of the $\chi^2$ per degree of freedom, 2.8), with a slight downward curvature. Nothing indicates a threshold: a fit of $r = k\,(x - x_0)$ for $x > x_0$ gives $x_0 = -0.001 \pm 0.011$, which places any threshold below $x = 0.017$ (one-sided 95\% bound), that is, below $\tau - 1 \approx 1\times10^{-6}$ for $S/D = 15$. Above $r \approx 0.4$, the curve of $S/D = 10$ separates from those of the more slender rods. The variable $x$ has a direct geometric meaning: for a rod whose axis deviates from the straight line by small angles $\theta(s)$, $\tau - 1 \approx \langle\theta^2\rangle/2$, so that the lateral excursion of the axis over the length of the rod is of order $S\sqrt{\tau - 1}$, and $x$ compares it with the diameter (Sec.~\ref{sec:discussao}).

\begin{figure}[tbp]
    \centering
    \includegraphics[width=\columnwidth]{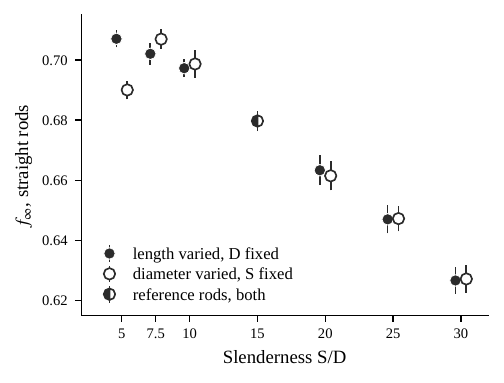}
    \caption{Solid fraction of unbounded stacks of straight rods, $f_\infty$, against $S/D$, with the length varied at a fixed diameter (filled symbols; length campaign, and $S/D$ = 7.5 and 25 from the slenderness campaign) or the diameter varied at the reference length (open symbols; $S/D = 5$ from the length campaign, 10 and 20 from the box campaign, 7.5, 25 and 30 from the slenderness campaign), in boxes $10D$ wide filled to a mean height of $10D$; half-filled: the reference rods, $S/D = 15$, which belong to both series. The two series are shifted slightly sideways. Means of 20 to 30 stacks (10 or 11 in the box campaign); bars: 95\% confidence intervals.}
    \label{fig:comprimento}
\end{figure}

The collapse depends little on how the slenderness is changed. In the length campaign the diameter is fixed and the rods are made longer or shorter. Straight rods then pack less densely as they become more slender, with $f_\infty$ = 0.707, 0.697, 0.680, 0.663 and 0.627 for $S/D$ = 5, 10, 15, 20 and 30 (0.702 and 0.647 for $S/D$ = 7.5 and 25, slenderness campaign), and changing the diameter at the reference length, in boxes of the same size in units of $D$, gives the same values within 0.002 for $S/D$ = 10, 20, 25 and 30 (Fig.~\ref{fig:comprimento}): the decrease follows $S/D$, not the length itself. It comes mostly from the taper and from the small yaw at release, whose effects grow with $S/D$: the taper changes the diameter along a rod by $AS/D$ in units of $D$, and a yaw of up to $5^\circ$ moves the ends of a rod sideways by up to $0.044\,S$, or $1.3D$ at $S/D = 30$. In test runs that repeat ten stacks of each straight-rod condition of the length campaign with the same seeds (taper and yaw campaign, Table~\ref{tab:campanhas}), the decrease of $f_\infty$ from $S/D = 5$ to 30, 0.086 in these stacks, falls to 0.062 without the taper, to 0.046 without the yaw and to 0.017 without either. Only the shortest rods differ by route: 0.707 against 0.690 at $S/D = 5$ and 0.702 against 0.707 at $S/D = 7.5$.

For tortuous rods, $r$ falls close to the curve of the transition and onset campaigns (Fig.~\ref{fig:transicao}): for $S/D$ from 10 to 25, by either route, it lies within 0.017 of the curve of $S/D = 15$ from $x = 0.14$ to 5.6, and the slope at small $x$ obtained from this campaign alone, $0.310 \pm 0.017$ (seven conditions with $x \leq 0.75$; error scaled as above, with a $\chi^2$ per degree of freedom of 5.3), agrees with 0.284 within two standard errors. The shortest and the most slender rods deviate more. For $S/D = 5$, $r$ lies above the curve near $x \approx 1$, by up to 0.036 at a fixed diameter and 0.022 at the reference length, and the most tortuous of these rods ($\tau = 1.30$, reference length) lie 0.022 below it at $x = 2.8$; for $S/D = 7.5$, by either route, $r$ lies 0.020 to 0.023 above the curve at $x$ = 1.2 to 1.7; for $S/D = 30$, by either route, $r$ lies 0.013 to 0.017 below the curve at $x \approx 0.4$, within 0.006 of it at $x = 4.8$ and 0.017 to 0.021 above it at $x = 6.7$. These deviations are of the size of the wall correction itself: in the boxes of the length campaign, only $\bar{S}/3$ wide for $S/D = 30$, the measured relative drop lay within 0.013 of the curve near $x \approx 1$ for $S/D = 5$, above it by 0.021 and 0.047 at $x$ = 4.8 and 6.7 for $S/D = 30$, and below it by 0.051 at $x = 2.8$. The wall correction of the straight rods of $S/D$ = 5 and 30 was tested directly in wider boxes (complement campaign; Sec.~\ref{sec:paredes}).

Figure~\ref{fig:transicao} gathers all the tortuous conditions of this work, 456 conditions with $S/D$ from 5 to 50 in boxes from $3.3D$ to $40D$ wide and from $2.5D$ to $40D$ high, each converted to an unbounded stack. Within the range of the transition and onset campaigns ($x$ = 0.07 to 8.1), 347 of the other 353 conditions lie within 0.04 of the curve of $S/D = 15$, and the 35 conditions with $x \leq 0.75$ give the same initial slope, $0.283 \pm 0.004$; beyond $x = 8.1$, reached only for $S/D \geq 15$, $r$ keeps growing, to 0.84 at $x = 28$ (Sec.~\ref{sec:aleatorio}). An empirical master curve with three parameters,
\begin{equation}
    1 - r = \frac{f_\infty}{f_{\infty,\mathrm{straight}}} =
    \begin{cases}
        \exp(-k x), & x \leq x_c , \\
        \exp\left[-k x_c (x/x_c)^{b}\right], & x \geq x_c ,
    \end{cases}
    \label{eq:mestra}
\end{equation}
with $k = 0.304 \pm 0.007$, $x_c = 0.91 \pm 0.05$ and $b = 0.550 \pm 0.003$ (errors scaled by the square root of the $\chi^2$ per degree of freedom, 19), describes the 456 conditions with a root-mean-square deviation of 0.0143, and all but one lie within 0.04 of it. No smooth function of $x$ does much better (0.0140 for a polynomial of sixth degree in $\ln x$): the remaining deviations exceed the statistical errors of $r$ (median 0.004) and depend on the slenderness. In the ordered branch, the remaining fraction of solid thus falls exponentially with $x$; beyond $x_c \approx 1$, where about one neighbor per rod remains in near contact (Fig.~\ref{fig:estrutura}(a)), it decays as a stretched exponential with an exponent close to 1/2, $\exp(-0.29\,x^{0.55})$.

\subsection{Mechanism: aligned rods, broken line contacts}
\label{sec:mecanismo}

\begin{figure}[tbp]
    \centering
    \includegraphics[width=\columnwidth]{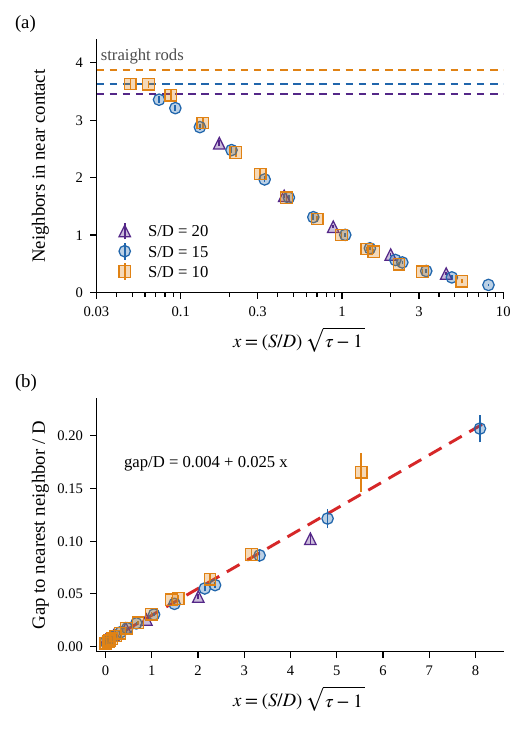}
    \caption{Structure in cross-sections of the stacks of the transition and onset campaigns. (a) Number of neighbors whose surfaces are closer than $0.05D$ against $x$; dashed lines: straight rods. (b) Median gap to the nearest neighbor, in units of $D$, against $x$; dashed line: weighted fit $0.004 + 0.025\,x$. Means over the stacks of each condition; bars: 95\% confidence intervals.}
    \label{fig:estrutura}
\end{figure}

Small tortuosities do not disorder the orientations of the rods. In the cross-sections, the alignment of the rods with the depth stays at $S_y \geq 0.98$ up to $\tau = 1.025$, where the tilt grows from 1.1--1.4$^\circ$ (straight rods) to only 3.6--3.8$^\circ$; only at $\tau = 1.30$ does $S_y$ fall to 0.89, with a tilt of $10^\circ$. What is lost is the contact along the rods. The number of neighbors whose surfaces are closer than $0.05D$ falls from 3.4--3.9 for straight rods to 2.5--3.0 at $\tau - 1 = 2\times10^{-4}$, to about 1 at $x \approx 1$ and to 0.13--0.20 at $\tau = 1.30$ (Fig.~\ref{fig:estrutura}(a)). The closest contacts go first: with a threshold of $0.01D$, the number falls from 2.0--2.8 for straight rods to 1.3--1.7 already at $\tau - 1 = 2.4\times10^{-5}$ ($S/D$ = 15 and 10) and to 0.6--1.0 at $\tau - 1 = 2\times10^{-4}$. The median gap to the nearest neighbor grows nearly linearly with $x$, as $0.004 + 0.025\,x$ diameters, that is, about 2.5\% of $S\sqrt{\tau - 1}$ in absolute terms (Fig.~\ref{fig:estrutura}(b); weighted fit to the 33 tortuous conditions, which deviate from it by up to 14\% for $x \geq 0.4$, more than their statistical errors; for $S/D = 20$ the gap lies 11 to 13\% below the fit at $x$ = 2 and 4.4). The hexagonal order is moderate even for straight rods, $\psi_6$ = 0.52--0.55, because of the dispersion of diameters and the taper, and it decreases slowly, to 0.37--0.39 at $\tau = 1.30$. All these structural measures fall close to single curves of $x$ for the three slenderness ratios, even above $x \approx 2$, where $r$ does not.

\begin{figure}[tbp]
    \centering
    \includegraphics[width=\columnwidth]{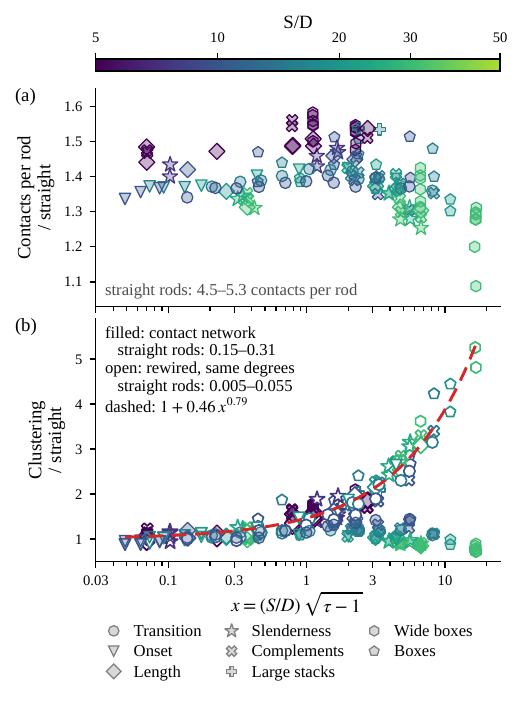}
    \caption{Contact network of the bulk of the stacks in all the campaigns with contacts (2\,700 stacks), each quantity divided by its value for straight rods of the same length and diameter in the same box or, where no straight rods were simulated in that box, by their mean over the other boxes (ranges of the straight-rod values in each panel). (a) Number of contacts per rod $Z$ and (b) clustering coefficient of the network (filled symbols) and of networks rewired at fixed degrees (open symbols; only with straight rods in the same box, since this value depends on the size of the network), against $x$; dashed line: fit of $1 + a_{\mathrm{r}} x^{b_{\mathrm{r}}}$ to the open symbols, with $a_{\mathrm{r}} = 0.46$ and $b_{\mathrm{r}} = 0.79$. Each symbol is one condition in one box; color: $S/D$; shape: campaign. Contact points between the same two rods closer than 1.5 segment lengths are merged into one contact. The 95\% confidence intervals [typically $\pm0.03$ in (a), $\pm0.07$ and $\pm0.24$ in (b)] are left out.}
    \label{fig:rede}
\end{figure}

The contact network shows the same change from the side of the contacts (Fig.~\ref{fig:rede}), but abruptly. In stacks of straight rods, a rod of the bulk has 5.1, 4.9 and 4.7 contacts ($S/D$ = 20, 15 and 10), each made of 2.8 to 2.9 contact points spread over one to two diameters: the rods touch along short lines, since taper and the dispersion of diameters prevent contact along their whole length. Already at the smallest tortuosity, $\tau - 1 = 2.4\times10^{-5}$ ($x$ = 0.05--0.07), each contact becomes nearly a point (1.2 to 1.3 points per contact), and the number of contacts per rod jumps to 6.8 ($S/D = 15$) and 6.3 ($S/D = 10$): a rod now touches each of its 4.4 to 4.7 distinct neighbors at about 1.45 separate places. From $x = 0.05$ to 8, $Z$ then stays between 6.3 and 7.3, while $f_\infty$ falls from 0.70 to 0.29. The line contacts are thus broken where the drop of $f$ has barely begun, at $r$ = 0.01--0.02. The other campaigns, with $S/D$ from 5 to 30 and boxes up to $40D$ wide, show the same jump at their smallest tortuosity (Fig.~\ref{fig:rede}(a)): $Z$ rises to 1.44--1.49 times its straight-rod value for $S/D = 5$ and to 1.31--1.35 times for $S/D = 30$, and in all tortuous conditions a contact has on average 1.03 to 1.28 points (1.03 to 1.14 for $x \geq 1$), whatever the number of points of the line contacts of the straight rods (2.2 to 3.7, according to the length of the axis segments relative to $D$).

The clustering coefficient of the contact network stays within a factor of two of its value for straight rods: tortuosity raises it up to 1.9 times for $S/D = 5$ and lowers it to 0.72 times for $S/D = 30$ (filled symbols in Fig.~\ref{fig:rede}(b)). The network is more clustered than random networks with the same degrees (clustering coefficients of 0.20 to 0.31 for $S/D$ = 10 to 20, against 0.01 to 0.14 after rewiring), but the clustering of the rewired networks grows steadily with $x$ (open symbols), as $1 + a_{\mathrm{r}} x^{b_{\mathrm{r}}}$ with $a_{\mathrm{r}} = 0.46 \pm 0.02$ and $b_{\mathrm{r}} = 0.79 \pm 0.02$ (root-mean-square deviation 0.20), to about four times its straight-rod value at $x \approx 10$. This growth comes from the number of rods and their degrees, not from how the contacts are arranged. A large random network of $N$ nodes with given degrees has a clustering coefficient $(\langle k^2\rangle - \langle k\rangle)^2/(N\langle k\rangle^3)$ \cite{Newman2003}, and the rewired networks have 0.94 times this value (median over 1\,615 stacks, with $N$ the number of rods in the stack and the moments of the degrees of its bulk rods). In the same box, a stack of tortuous rods holds fewer rods, down to 0.29 times as many as a stack of straight rods, and each of them has more neighbors, so that more triangles close by chance. The ratio of the clustering coefficient of the contact network to that of the rewired networks therefore falls with $x$, to a quarter of its straight-rod value at $x \approx 10$: tortuous rods keep the triangles of mutual contacts of a dense packing, but in a stack of fewer and better connected rods chance alone closes a larger share of them.

\begin{figure*}[tbp]
    \centering
    \includegraphics[width=\textwidth]{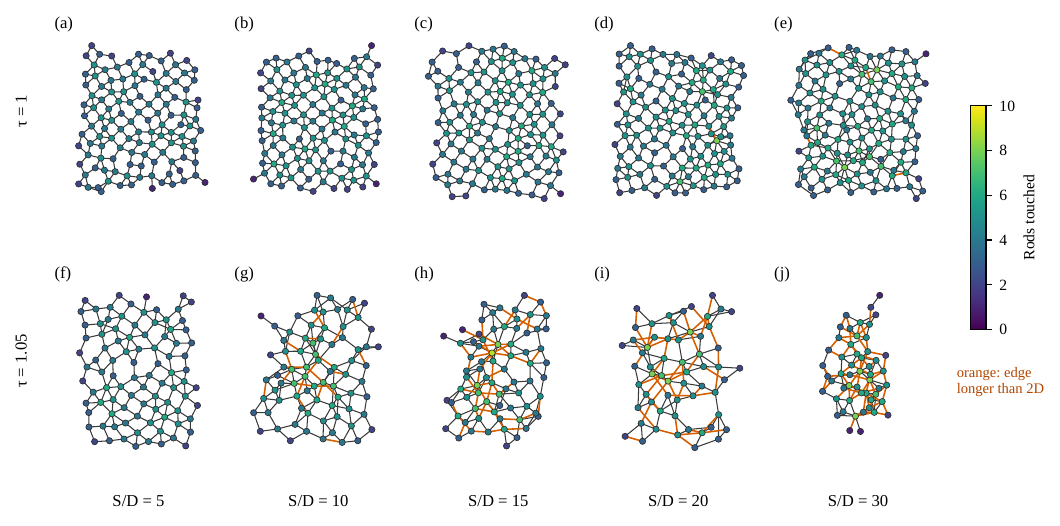}
    \caption{Contact networks of stacks of straight rods (a)--(e) and of rods with $\tau = 1.05$ (f)--(j), for $S/D$ = 5, 10, 15, 20 and 30 (length campaign: $D$ fixed, box $10D$ wide filled to a mean height of $10D$; for each condition, the stack whose solid fraction is closest to the condition mean). Nodes: rods, colored by the number of other rods each touches; edges: pairs of rods in contact (contacts with the floor and walls are left out). Each network is drawn by its topology, with the Kamada--Kawai layout \cite{Kamada1989} (drawing distances close to the numbers of hops), started from the positions of the rods in the cross-section and rotated to match them. Orange: edges between rods whose mean axes lie more than $2D$ apart in the cross-section. Rods outside the largest connected group are not drawn.}
    \label{fig:rede2d}
\end{figure*}

The network is weakly assortative (0.07 to 0.24, condition means of the transition and onset campaigns) and has a narrow degree distribution, mostly between 3 and 7 neighbors, without a long tail. Drawn by its topology (Fig.~\ref{fig:rede2d}), the network of straight rods is a nearly regular two-dimensional lattice of short edges, while tortuous rods add edges between rods whose mean axes lie more than $2D$ apart in the cross-section: at $\tau = 1.05$, 1\% of the edges for $S/D = 5$, 10\% for $S/D = 10$ and 56\% for $S/D = 30$, against at most 1.3\% for straight rods (length campaign).

\begin{figure}[tbp]
    \centering
    \includegraphics[width=\columnwidth]{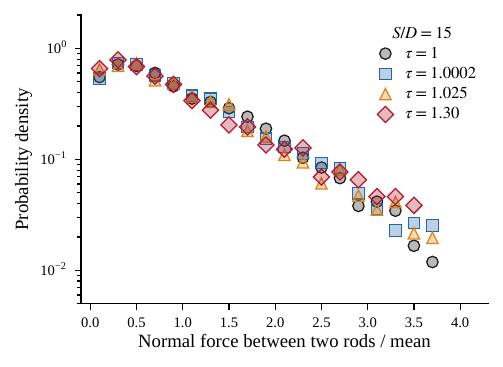}
    \caption{Probability density of the normal force between two rods (summed over their contact points; pairs with a rod of the bulk), divided by its mean in each stack, for $S/D = 15$ (transition campaign, 20 to 30 stacks per tortuosity; forces from the constraint solver of MuJoCo at the saved positions; bins of 0.2, those with fewer than 10 pairs left out).}
    \label{fig:forcas}
\end{figure}

Contacts become more vertical with tortuosity: the fraction of contact normals within $45^\circ$ of the vertical grows from 53--55\% for straight rods to 59--65\% at the largest tortuosities. The normal forces between pairs of rods in the bulk (summed over their contact points) have coefficients of variation of 0.71 to 0.89 in the transition campaign, larger for the more tortuous rods, and 9 to 14\% of the pairs carry more than twice the mean force; the distribution hardly changes from straight rods to $\tau = 1.30$, with a tail that decays roughly exponentially (Fig.~\ref{fig:forcas}). The onset campaign gives coefficients up to 0.04 higher at comparable tortuosities; rebuilding its forces from the saved positions changes them by less than 0.001, so the difference does not come from the rebuilding.

\subsection{Disordered branch and random contact packing}
\label{sec:aleatorio}

For $\tau \geq 1.025$ ($x \gtrsim 1.5$ for $S/D \geq 10$), few neighbors remain in near contact (Fig.~\ref{fig:estrutura}(a)), and the rods, though still largely aligned ($S_y = 0.96$ at $\tau = 1.10$ and 0.89 at $\tau = 1.30$), form a disordered packing in the cross-section (Figs.~\ref{fig:pilhas}(c), \ref{fig:pilhas}(d), \ref{fig:pilhas}(g) and \ref{fig:pilhas}(h)). For this branch we use the tortuosity and diameter campaigns, which cover $S/D$ from 10 to 50, and the solid fraction of an unbounded stack, $f_\infty$ (Sec.~\ref{sec:medidas}). Here $f_\infty$ depends strongly on the slenderness. Straight rods pack with $f_\infty$ = 0.670 to 0.694, almost independently of $S/D$; in these campaigns the relative taper is the same at every $S/D$ (Sec.~\ref{sec:campanhas}), whereas in the length campaign, with a fixed $A$, $f_\infty$ of straight rods falls from 0.707 to 0.627 between $S/D$ = 5 and 30 (Fig.~\ref{fig:comprimento}). A mean tortuosity of 1.025 lowers $f_\infty$ by a factor of 1.4 for $S/D = 10$ and 2.7 for $S/D = 50$, and $f_\infty$ keeps decreasing, more slowly, up to $\tau = 1.30$. At $\tau = 1.10$, $f_\infty$ = 0.399 for $S/D = 10$ and 0.153 for $S/D = 50$.

In this branch, $f_\infty$ is well described by the empirical relation
\begin{equation}
    \ln f_\infty = b_0 + \left[b_1 + b_2 \ln(S/D)\right]\ln(\tau - 1) + b_3 \ln^2(S/D) ,
    \label{eq:quatro}
\end{equation}
which reproduces the 52 tortuous conditions with $1.025 \leq \tau \leq 1.30$ and $10 \leq S/D \leq 50$ with a root-mean-square error of 1.1\% (coefficients in Table~S4 of the Supplemental Material \cite{SM}). The effective exponent of $\tau - 1$, $b_1 + b_2\ln(S/D)$, goes from $-0.12$ for $S/D = 10$ to $-0.32$ for $S/D = 50$. In terms of the relative drop $r$, this branch continues the transition: at the eight conditions common to both sets of campaigns ($\tau \geq 1.025$, $S/D$ = 10 and 15), the two give values of $r$ that differ by $-0.005$ to $+0.008$ (Fig.~\ref{fig:transicao}). Against $x$, the slenderness ratios from 10 to 50 nearly collapse, but in these two campaigns the collapse improves when the exponent of $\tau - 1$ is lowered: around a cubic polynomial in $\ln x_\nu$, with $x_\nu = (S/D)(\tau - 1)^\nu$, the residuals of $r$ have a root-mean-square of 0.015 for $\nu = 1/2$ and are smallest, 0.009, for $\nu = 0.40$, and a single curve $f_\infty = f_0/(1 + B x_\nu^m)$ fitted to $f_\infty$ gives the same exponent, $\nu = 0.393 \pm 0.008$, with systematic residuals of up to 5.4\%. Over all the campaigns the preference is weaker: for the 392 conditions with $x \geq 1.5$ ($S/D$ from 5 to 50), the root-mean-square is 0.014 for $\nu = 1/2$ and 0.012 at the best exponent, $\nu \approx 0.44$ (0.015 around the master curve, Eq.~\eqref{eq:mestra}). The disordered branch thus prefers a slightly smaller exponent, as if the slenderness entered a second time, through the excluded volume of the rods, but the gain over $\nu = 1/2$ is small, and a single curve in $x$ describes both branches.

\begin{figure}[tbp]
    \centering
    \includegraphics[width=\columnwidth]{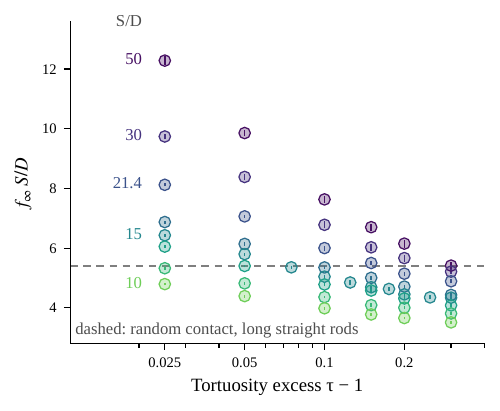}
    \caption{Disordered branch (tortuosity and diameter campaigns; $f_\infty$ from the size correction of Sec.~\ref{sec:medidas}): product of $f_\infty$ and the slenderness against the tortuosity excess, for $S/D$ from 10 to 50 (labels; the unlabeled series are $S/D$ = 11.5, 13.6 and 16.7). Dashed line: random contact value for long straight rods, 5.4 \cite{Philipse1996}; bars: 95\% confidence intervals.}
    \label{fig:finf}
\end{figure}

The disordered branch approaches random contact packing. For the most slender rods at $\tau = 1.30$, $f_\infty S/D$ = 5.2 ($S/D = 30$) and 5.4 ($S/D = 50$) (Fig.~\ref{fig:finf}), close to the value of about 5.4 for random packings of long straight rods \cite{Philipse1996} and to the 5.05 $\pm$ 0.19 of the fibers of Milewski \cite{Milewski1978,Nardin1985}; it falls to 3.5 for $S/D = 10$, where the random contact equation needs its correction for short rods \cite{Williams2003}. With the full equation of Williams and Philipse for spherocylinders, $\phi = \langle\gamma\rangle(2 + 3\alpha)/(6\alpha^2 + 24\alpha + 16)$, where $\alpha$ is the length of the cylinder in diameters \cite{Williams2003}, taking $\alpha = S/D$ and $\langle\gamma\rangle = 10.8$ contacts per rod, $f_\infty$ at $\tau = 1.30$ differs from the prediction by $-13$ to $+7\%$ for $S/D$ from 10 to 50 ($-20$ to $+5\%$ with $\alpha = S/D - 1$, a spherocylinder as long as the rod). This agreement comes from two deviations that nearly cancel. The fraction $f_\infty$ counts the solid of the rods that protrude above the mean height (Sec.~\ref{sec:paredes}), whereas the random contact equation describes the interior of a packing, and the interior of these stacks is both looser and less connected than an isotropic random packing: $\phi_{\mathrm{int}} S/D = 3.6$ (3.2 to 3.9) for $S/D = 30$ at $\tau = 1.30$, and $\phi_{\mathrm{int}}$ lies 20 to 35\% below the prediction with $\langle\gamma\rangle = 10.8$ for $S/D$ = 10 to 30.

The contact numbers measured in the bulk test the equation directly (Fig.~\ref{fig:rede}(a)): the ratio $\phi_{\mathrm{int}}(S/D)/(Z/2)$, which is 1 for the random contact equation with Philipse's $\langle c\rangle = Z/2$, is 4.7, 3.9 and 2.7 ($S/D$ = 20, 15 and 10) for straight rods, which pack far denser than a random contact packing with the same number of contacts. It drops to 3.2, 2.7 and 2.1 when the line contacts break (at the smallest tortuosity simulated for each $S/D$), and then falls steadily, to 1.60 at $\tau = 1.05$ for $S/D = 20$, and to 1.23 and 1.07 at $\tau = 1.10$ and 1.01 and 0.87 at $\tau = 1.30$ for $S/D$ = 15 and 10. These contact numbers are those of the bulk of the reference box; in a box $10D$ wide, $Z$ lies 7 to 12\% below its value in an unbounded stack (Sec.~\ref{sec:paredes}). In the wider boxes of the box campaign, where $Z$ at $\tau = 1.30$ is 4 to 10\% larger than in boxes $10D$ wide, the ratio is 0.78 for $S/D = 10$ (box $20D$ wide), 0.90 for $S/D = 15$ ($30D$) and 1.07 for $S/D = 20$ ($20D$), and in the wide-box campaign it is 0.96 to 1.15 for $S/D = 30$ (20 to $40D$), with $Z/2 = 3.4$. The interior of the most tortuous stacks is thus a random contact packing with its own number of contacts, about 7 per rod instead of the 10.8 of isotropic random packings; with $f_\infty$ in place of $\phi_{\mathrm{int}}$, the same ratios in the wider boxes are 0.97 to 1.52.

\subsection{Walls and finite size}
\label{sec:paredes}

\begin{figure*}[tbp]
    \centering
    \includegraphics[width=\textwidth]{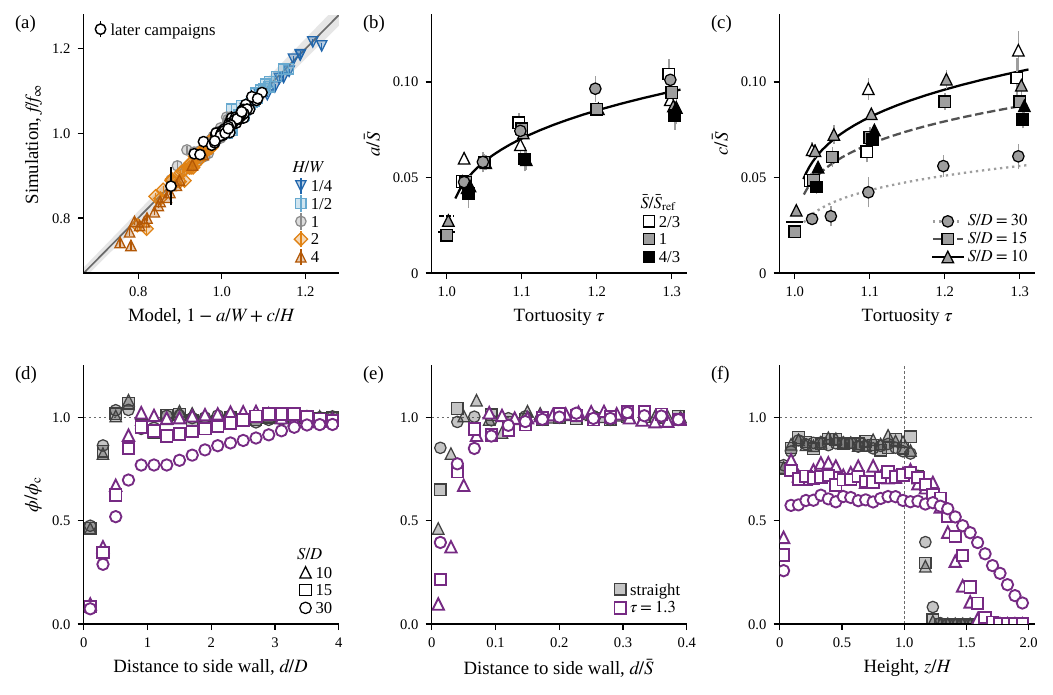}
    \caption{Effect of the width $W$ and height $H$ of the stack (CV = 10\%). (a) Simulated solid fraction divided by the fitted $f_\infty$ of its combination of rod length, diameter and $\tau$, against the factor $1 - a/W + c/H$ of Eq.~\eqref{eq:tamanho}, by ratio $H/W$ (size campaign) and for the later box campaigns (open circles); gray band: $\pm2\%$. (b) Wall length $a$ and (c) height length $c$, relative to $\bar{S}$, fitted to the boxes of each combination of rod length, $S/D$ and $\tau$ of the size and scale campaigns (symbols; shape by $S/D$, fill by $\bar{S}/\bar{S}_{\mathrm{ref}}$) and given by Eq.~\eqref{eq:ac} (lines); bars at $\tau = 1$: straight rods [dashed in (b): $S/D = 10$, set by the minimum wall length $0.30D$]. (d)--(f) Profiles of solid fraction in stacks $10D$ high of straight rods (filled) and of rods with $\tau = 1.30$ (open), for $S/D$ = 10, 15 and 30 (shape), averaged over all the box widths simulated for them ($10D$ to $40D$): (d) across the width, against the distance $d$ to the nearer side wall in diameters and (e) in mean rod lengths; (f) over the height, against the height divided by the mean height $H$ of each stack, over the central third of the width. All are divided by the solid fraction of the central third of the box, $\phi_{\mathrm{c}}$; dotted lines: $\phi = \phi_{\mathrm{c}}$ and $z = H$.}
    \label{fig:tamanho}
\end{figure*}

The size of the stack changes $f$ markedly, and the more so the more tortuous the rods (Fig.~\ref{fig:tamanho}(a)). Relative to the reference box, $f$ ranges from 0.76 times in a box with $H = 4\bar{S}/3$ and $W = \bar{S}/3$ to 1.19 times in one with $H = \bar{S}/3$ and $W = 4\bar{S}/3$. Fitted to all box campaigns, Eq.~\eqref{eq:tamanho} describes the 153 conditions of the size campaign with a root-mean-square error of 1.4\%. The wall length $a$ grows with tortuosity, from $0.021\,\bar{S}$ for straight rods (but not less than $0.30D$, below) to $0.048\,\bar{S}$ at $\tau = 1.025$ and $0.095\,\bar{S}$ at $\tau = 1.30$, and hardly depends on the slenderness (Fig.~\ref{fig:tamanho}(b)). A positive $a$ means a looser packing near the side walls, as in packings of spheres and rods \cite{Zou1996,Desmond2009,Freeman2019}. The height length $c$ grows with tortuosity and decreases with slenderness (Fig.~\ref{fig:tamanho}(c)): at $\tau = 1.10$, $c/\bar{S}$ = 0.043, 0.068 and 0.082 for $S/D$ = 30, 15 and 10, against 0.027 for straight rods. Its positive value means that the solid in the rods that protrude above the mean height, which counts in the solid volume but not in the height, outweighs any loosening near the floor. The scale campaign shows that, for tortuous rods, both lengths grow in proportion to the length of the rods: fitted freely, the exponents of $\bar{S}$ in $a$ and $c$ are $0.85 \pm 0.06$ and $0.71 \pm 0.06$, and $0.89 \pm 0.06$ and $0.84 \pm 0.07$ without the 12 conditions whose height is a quarter of the rod length, and lengths proportional to $\bar{S}$ reproduce the 90 conditions of the scale campaign with a root-mean-square error of 1.2\%. In units of the rod length, $a/\bar{S} \approx 0.05$--0.10 for tortuous rods; the side-wall coefficient of poured rods in cylinders, $C_R \approx -0.08$ \cite{Freeman2019}, corresponds in our notation to $a/\bar{S} = -2C_R \approx 0.16$. The length of the rods does not change $f_\infty$ itself: at the same $\tau$ and $S/D$, $f_\infty$ of rods 2/3 and 4/3 as long differs from that of the other campaigns by $-1.1$ to $+1.3\%$.

Four later campaigns test this description far from the boxes in which it was fitted (Table~\ref{tab:campanhas}): the box campaign, with $S/D$ = 10, 15 and 20 at the reference length in boxes 10 to $30D$ wide and $10D$ high; the two wide-box campaigns, with tortuous rods $\bar{S}_{\mathrm{ref}}/3$ and $2\bar{S}_{\mathrm{ref}}$ long at a fixed diameter ($S/D$ = 5 and 30) in boxes 10 to $40D$ wide and $10D$ high; and the complement campaign, with straight and nearly straight rods of the same lengths in boxes up to $40D$ wide. Together with the boxes $10D$ wide of the same rods in the transition and length campaigns, they comprise 72 boxes, 54 of them in the box and wide-box campaigns. With lengths proportional to the rod length alone, the law fitted to the size and scale campaigns predicts these 54 boxes with a root-mean-square error of 0.8\% (at most 2.5\%), but not the wall effect of the shortest straight rods: for $S/D = 5$, $f$ grows by 3.3\% from a box $10D$ wide to one $40D$ wide, against 0.9\% predicted, which corresponds to $a = (0.42 \pm 0.03)D$ instead of $a_0\bar{S} = 0.12D$. For $S/D = 30$ the prediction holds within 0.6\%. The wall layer of straight rods therefore does not thin in proportion to their length: for short rods it is set by the diameter, as for disks and spheres near flat walls, whose boundary layers are about one particle diameter thick \cite{Desmond2009}. We take $a \geq a_D D$ for all rods. Fitted to the size and scale campaigns alone, $a_D = 0.27 \pm 0.02$, and the law then predicts all 72 boxes with a root-mean-square error of 0.7\% (at most 2.6\%; Fig.~\ref{fig:tamanho}(a)); fitted to all 315 boxes, $a_D = 0.30 \pm 0.02$ ($\chi^2$ per degree of freedom of 3.6, against 4.0 without the minimum), and adding the later campaigns changes the other parameters by less than 0.7 standard errors. The minimum applies to straight rods with $S/D < 14$ and, near $\tau = 1$, to the shortest tortuous ones. The joint fit describes the 315 boxes with a root-mean-square error of 1.2\% and converts every stack of this work to an unbounded one (Sec.~\ref{sec:medidas}).

The contact statistics of the bulk also depend on the size of the stack. In the reference box the bulk holds from 163 rods per stack (straight rods, $S/D = 20$) to 6.6 ($\tau = 1.30$, $S/D = 10$), and at the same $x$ rods with $S/D = 10$ have 0.25 to 0.5 fewer contacts than rods with $S/D = 15$, and rods with $S/D = 20$ 0.3 to 0.4 more. The wide-box campaigns separate the width from the slenderness: there the number of contacts per bulk rod grows with the width as $Z = Z_\infty(1 - b_Z D/W)$, with $Z_\infty$ = 7.2 to 7.7 and $b_Z$ = 0.8 to 1.5 ($S/D$ = 5 and 30, $\tau$ = 1.05 to 1.30), so that $Z$ in a box $10D$ wide is 7 to 12\% below $Z_\infty$ (21\% for $S/D = 30$ at $\tau = 1.30$, whose bulk holds only five rods). With $b_Z$ between 1 and 1.5, the widths of the reference box, $W/D$ = 6.7, 10 and 13.3, would account for the differences between slenderness ratios. The fraction of contacts between rods more than two diameters apart, the number of contact points per contact and the clustering coefficient do not change with the width.

The profiles of solid fraction show where these lengths come from (Figs.~\ref{fig:tamanho}(d)--\ref{fig:tamanho}(f)). Near a side wall, the solid fraction of straight rods falls to about half its value at the center of the box, peaks at about $0.6D$, where the first layer of rods lies against the wall, and is flat beyond about $1.5D$; the profiles for $S/D$ = 10 to 30 collapse when the distance is measured in diameters (Fig.~\ref{fig:tamanho}(d)). Integrated across the layer, the deficit gives $a = (0.26 \pm 0.02)D$ (12 boxes, $S/D$ = 5 to 30), close to the minimum wall length of the fit, $0.30D$. At $\tau = 1.30$ the depleted layer is thicker and scales with the length of the rods: the profiles for $S/D$ = 10 to 30 collapse in $d/\bar{S}$ and reach the central value at about $0.15\bar{S}$ (Fig.~\ref{fig:tamanho}(e)), and the deficit is $(0.062 \pm 0.005)\bar{S}$ in the boxes at least $20D$ wide, two thirds of the $0.095\,\bar{S}$ of Eq.~\eqref{eq:ac}. For straight rods with $S/D \geq 20$ the law gives a longer wall length, $0.021\bar{S}$ (0.43 and $0.64D$ for $S/D$ = 20 and 30), which also takes up a slight loosening of the whole interior in narrow boxes: the solid fraction of the central third is 1 to 2\% lower in a box $10D$ wide than in one $20D$ wide, about two standard errors. At the floor the deficit is at most $0.4D$.

Over the height, the solid fraction of the interior is uniform but lower than $f$ (Fig.~\ref{fig:tamanho}(f)): $\phi_{\mathrm{int}}$ is 0.87 to 0.88 times the solid fraction of the central third for straight rods and 0.75 to 0.61 times at $\tau = 1.30$ ($S/D$ = 10 to 30); the rest of the solid lies above the mean height. The rays that define $H$ stop at the first rod they meet, so that each column of the height map counts as full up to its topmost rod, and in stacks $10D$ high the solid above $H$ equals a layer of the interior 1.5 to $1.9D$ thick for straight rods and 0.2 to $0.4\bar{S}$ thick at $\tau = 1.30$. This layer thickens as the stack grows, from $1.6D$ to $2.7D$ for straight rods with $S/D = 15$ and from $2.5D$ to $3.6D$ at $\tau = 1.025$ when $H$ doubles from $10D$ to $20D$; the term $c/H$ of Eq.~\eqref{eq:tamanho} takes up only the part that does not grow with $H$, and $f_\infty$ keeps the rest. Over the 154 conditions with saved states, $f_\infty/\phi_{\mathrm{int}}$ = 1.08 to 1.17 for straight rods and grows with tortuosity, to 1.19 to 1.31 at $\tau = 1.30$ for $S/D$ = 5 to 20 and 1.33 to 1.61 for $S/D = 30$ (boxes at least $20D$ wide). The solid fraction $f_\infty$ is thus that of an unbounded stack measured with the mean height of its top surface; its interior is looser, and Sec.~\ref{sec:aleatorio} uses $\phi_{\mathrm{int}}$ to compare the packing with the random contact equation.

\subsection{Robustness}
\label{sec:robustez}

Table~S2 of the Supplemental Material \cite{SM} gives the change in $f$ produced by each variant of the sensitivity study. Halving the time step or the segment length, a stricter settling criterion and a stiffer contact changed $f$ by at most 2.9\%, and a lower density, which scales all masses and contact forces alike, by at most 0.9\%. Friction had the largest physical effect, growing with tortuosity: $\mu = 0.30$ raised $f$ by 2.3\% for straight rods and by up to 10.3\% at $\tau = 1.30$, and $\mu = 0.90$ lowered it by up to 5.7\%. The protocol mattered mainly near $\tau = 1$, where the order is decided. A yaw of $\pm15^\circ$ instead of $\pm5^\circ$ lowered $f$ by 12.0\% for straight rods and by 7.5\% at $\tau = 1.025$, but had no significant effect from $\tau = 1.10$ on, and releasing each rod at a random position across the width, instead of over the lowest gap, lowered $f$ by 2 to 4\% for $1.025 \leq \tau \leq 1.10$. Untapered rods packed 1.7 to 7.1\% denser, and strongly tapered ones 2.8 to 5.5\% looser.

The roll of each rod about its axis is drawn at random in all campaigns. A person placing a piece would rather lay it on its most stable side. We therefore repeated five tortuosities of the transition campaign ($S/D = 15$) with each rod laid in the roll that minimizes the height of its center of mass on a plane, with the same rods in the same order (paired seeds). The paired differences of $f$ were $+0.6 \pm 0.7\%$ ($\tau = 1.002$), $+0.4 \pm 0.9\%$ (1.01), $-0.5 \pm 1.4\%$ (1.025), $-2.1 \pm 1.5\%$ (1.10) and $-0.2 \pm 2.3\%$ (1.30; 95\% confidence intervals, 20 stacks each); only the difference at $\tau = 1.10$ was significant ($p = 0.010$, one of five tests). Laying each rod on its most stable side therefore changes $f$ by at most about 2\%, much less than tortuosity does.

\section{Discussion}
\label{sec:discussao}

Why is the order of straight rods so fragile? In an aligned deposit, each rod settles into the groove between two rods of the layer below, and the packing is that of the cross-sections, a deposit of disks. A tortuous rod cannot fit its groove along its whole length. If its axis deviates from the straight line by small angles $\theta(s)$, then $L = \int_0^S \cos\theta\,ds$ and $\tau - 1 \approx \langle\theta^2\rangle/2$, so that the axis wanders laterally by a distance of order $\delta \sim S\sqrt{\tau - 1}$ over the length of the rod. When $\delta$ is comparable to the diameter, the rod can no longer lie in contact with its neighbors along a line, and the line contact breaks into a few point contacts. The relevant variable is $\delta/D \sim x$, and since $\delta$ grows as the square root of $\tau - 1$, the drop of $f$ is steepest at the smallest tortuosities. At the smallest tortuosity simulated, the excursion, about $0.05D$, is still several times larger than the overlaps that the soft contacts allow (below $0.007D$), which is why the line contacts are already broken there; for real wood, the corresponding scale would be set by the roughness and compliance of the surfaces. The same argument appears in the random sequential insertion of fibers, where a misalignment $\Delta\theta$ opens voids of width $\Delta\theta\,L$ and the loss of density grows with $(L/d)\,\Delta\theta$ \cite{Evans1989}. The measured gap to the nearest neighbor, about 2.5\% of $S\sqrt{\tau - 1}$, is a small fraction of the excursion: the rods still nest partially. A uniform gap of this size would lower $f$ by about $2\times0.025\,x = 0.05\,x$, much less than the observed $0.28\,x$, so the loss comes mainly from the rearrangement of the cross-section, in which neighbors no longer sit in contact at the bottom of the grooves.

The contact network separates two quantities that the random contact equation ties together, the number of contacts and the packing fraction. With line contacts, straight rods with $S/D$ = 10 to 20 have 4.7 to 5.1 contacts per rod in the reference box (up to 5.2 in wider boxes) but are packed at three to five times the density of a random contact packing with that number of contacts. When the line contacts break, already at the smallest tortuosity, $Z$ jumps to 6.3--7.3 and then stays nearly constant over a hundredfold range of $x$, while $f$ halves. For frictional rigid bodies without symmetry, which have six degrees of freedom, isostatic counting gives $Z = 6 + 1 = 7$ \cite{Donev2004}, close to the values measured here (6.3--7.3 in the reference box, 7.2--7.7 extrapolated to wide boxes); frictional packings can be hyperstatic \cite{Silbert2002}, and the count of contacts depends on how they are defined \cite{Williams2003,Wouterse2009,Jung2025}. In this range the rods remain aligned, and $f$ is set by the gaps between nearly parallel rods rather than by the number of their contacts. As $x$ grows, the ratio $\phi_{\mathrm{int}}(S/D)/(Z/2)$ falls steadily, and it approaches 1, the value of the random contact equation, only at $\tau = 1.30$, where the orientations have begun to spread ($S_y = 0.89$). The stacks thus cross over from a packing of aligned rods, controlled by the lateral excursion of the axis, to a random contact packing, controlled by the excluded volume. In isotropic packings, curving rods lowers their excluded volume and raises the density \cite{Meng2012curvos,Nan2014}; in aligned deposits, as in two-dimensional simulations \cite{Lu2016curvos}, curvature lowers it, because it destroys the order. Our results show that the second effect starts at the smallest curvature and dominates the whole range of tortuosities studied.

\begin{figure}[tbp]
    \centering
    \includegraphics[width=\columnwidth]{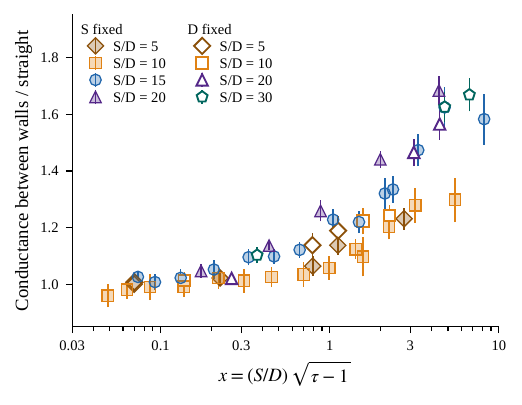}
    \caption{Conductance between the side walls of the stacks, divided by that of straight rods of the same length and diameter in the same box, against $x$. Each stack is taken as a resistor network in which the rods are perfect conductors and every pair of touching bodies, rods or walls, has the same conductance; the floor does not conduct. Filled symbols: rods of the reference length (transition and onset campaigns, and $S/D = 5$ from the length campaign); open symbols: length varied at a fixed diameter (length campaign). Means of 20 to 50 stacks; bars: 95\% confidence intervals, divided by the same straight-rod value.}
    \label{fig:transporte}
\end{figure}

The contact network also matters for transport. Between particles that conduct much better than the medium around them, heat or current passes near the contacts \cite{Batchelor1977}, and network analysis of granular packings \cite{Papadopoulos2018} has shown that the organization of their contacts affects heat conduction \cite{Smart2007}. As a simple measure, we treated each stack as a resistor network between its side walls, with the rods as perfect conductors and the same conductance for every pair of touching bodies. This topological conductance stays within 4\% of that of straight rods for $x \leq 0.13$, since a broken line contact still joins the same two rods, and then grows with $x$, to 1.57--1.68 times that of straight rods at $x$ = 4.4 to 8.2 for $S/D$ = 15 to 30, although the box holds less than half as many rods (Fig.~\ref{fig:transporte}); for $S/D$ = 5 and 10 it reaches at most 1.30. The gain goes with contacts between rods farther apart: for $S/D = 15$, the centers of more than a third of the pairs of touching rods in the bulk lie more than two diameters apart in the cross-section at $\tau = 1.10$, and of more than half at $\tau = 1.30$, against almost none for straight rods. The topological conductance ignores the nature of the contacts, which also changes with tortuosity: the line contacts of straight rods break into nearly point contacts (Sec.~\ref{sec:mecanismo}), and the conductance of a contact grows with the radius of the region where the bodies touch \cite{Batchelor1977}. Transport through such stacks thus depends on both the topology of the network and the nature of its contacts.

These results bear on stacked wood. Forest mensuration describes the crookedness of logs by their largest bow divided by their length; for a single circular arc, $\tau - 1 = (8/3)(s/C)^2$, where $s$ is the bow height and $C$ the chord. The crookedness classes used in simulations of log stacks, with mean bow-to-length ratios of 0.005, 0.015 and 0.037 \cite{deMiguel2021tortuosidade}, correspond to $\tau - 1 \approx 7\times10^{-5}$, $6\times10^{-4}$ and $4\times10^{-3}$, inside the range in which we find the steepest loss of order; the comparison is indicative, since a log bent in a single arc may lose order differently from our rods, which bend at many points. Logs that are crooked by commercial standards are thus already on the ordered branch of the transition, and the penalties applied to crooked wood in conversion tables, of 3 to 8 percentage points \cite{deMiguel2023revisao}, are of the order of the drop of $f$ we find at $x \approx 0.3$. Firewood cut from shrubby vegetation, whose pieces are much more crooked, would lie on the disordered branch.

The model has limitations. All rods come from one generator, a freely rotating chain with a fixed bending angle; rods bent in a single arc, or with localized kinks, may lose order differently at the same $\tau$. Contacts are soft, with a time constant of 4~ms, and the overlaps they allow are small compared with the gaps that control the transition. The stacks have rigid walls and no periodic boundaries; the wall law converts the solid fraction to that of an unbounded stack, but for rods with $S/D \leq 10$ the conversion depends on how the wall length of straight rods is described, which moves their relative drop by up to 0.015. The bulk of the most tortuous stacks in the reference box contains few rods, and its contact numbers lie 7 to 12\% below those of wide boxes. Finally, the deposition protocol, with aligned release into the lowest gap, is what creates the order; random release positions lower $f$ by a few percent, and larger yaws lower it strongly for straight rods (Sec.~\ref{sec:robustez}).

\section{Conclusions}
\label{sec:conclusoes}

Sequential deposition of aligned straight rods produces ordered stacks, and tortuosity destroys this order without a threshold: a tortuosity excess of $2\times10^{-5}$ already lowers the solid fraction. The loss of solid fraction is controlled by the lateral excursion of the rod axis compared with the diameter, $x = (S/D)\sqrt{\tau - 1}$: for slenderness ratios from 5 to 50, changed through the diameter or through the length, and in boxes 3 to 40 diameters wide, the relative drop of the 456 tortuous conditions collapses onto one function of $x$, described within a root-mean-square deviation of 0.014 by an empirical master curve. It grows linearly, as $0.28\,x$, at small $x$, and beyond $x \approx 1$ the remaining fraction of solid decays as a stretched exponential, $\exp(-0.29\,x^{0.55})$. Tortuous rods remain aligned, but their line contacts break into point contacts already at the smallest tortuosity; the number of contacts per rod jumps from about 5 to 6.3--7.3 and then remains nearly constant while the solid fraction halves. At large tortuosity the interior of the stacks becomes a random contact packing with the number of contacts it actually has, about 7 per rod: its solid fraction times $S/D$ is close to half that number. The solid fraction based on the mean height of the top surface exceeds that of the interior, by about 10\% for straight rods and by 20 to 60\% for the most tortuous ones, because the rods that protrude above the mean height count in the solid volume but not in the height; this excess grows with the height of the stack and is part of $f_\infty$. The steepest part of this crossover lies at the crookedness of commercial logs. All these results refer to unbounded stacks: a wall law with lengths proportional to the rod length and a wall length of at least $0.3D$, fitted to boxes up to $40D$ wide and to rods from $\bar{S}_{\mathrm{ref}}/3$ to $2\bar{S}_{\mathrm{ref}}$ long, converts the solid fraction of a finite stack within about 1\%. The relative drop does not depend on how the slenderness is reached: from $S/D = 7.5$ to 30, rods made longer at a fixed diameter and rods made thinner at a fixed length fall on the same curve. For straight rods, the solid fraction decreases with $S/D$ mostly because the taper and the small yaw at release grow with $S/D$; without them it changes by less than 0.02 between $S/D = 5$ and 30.

\begin{acknowledgments}
This work was supported by the Conselho Nacional de Desenvolvimento Cient\'ifico e Tecnol\'ogico (CNPq), Brazil, through a Knowledge Dissemination Support fellowship (ADC, level 1C) to A.~F.~M. (grant No. 189785/2026-8), and by the Funda\c{c}\~ao Cearense de Apoio ao Desenvolvimento Cient\'ifico e Tecnol\'ogico (Funcap) (grant No. DE6-0284-00006.01.00/26). We thank the Universidade Regional do Cariri for supporting J.~M.~L.~R. and for the infrastructure of its Laborat\'orio de F\'isica Computacional Aplicada. The simulation and analysis code, the analysis of the results, the figures, the literature search and the drafting of the text were done with the assistance of a large language model (Claude, Anthropic), directed by the authors; the authors checked the code, the results, the figures and every reference against its source, and take full responsibility for the content.
\end{acknowledgments}

\section*{Data availability}
The data that support the findings of this article are openly available \cite{Zenodo2026}.

\appendix

\section{Random-walk generator}
\label{app:caminhante}

The walk starts at $\vec{u}_0 = (0, 0, 0)$, and the first segment ends at $\vec{u}_1 = (\delta S, 0, 0)$. With $\hat{v}_i = (\vec{u}_{i+1} - \vec{u}_i)/\delta S$, the next node is a point of the circle of radius $\delta S\sin\delta\theta$ perpendicular to $\hat{v}_{i-1}$ and centered at $\vec{u}_i + \delta S\cos(\delta\theta)\,\hat{v}_{i-1}$, chosen by an angle drawn uniformly in $[0, 2\pi)$. Every segment thus has length $\delta S$ and makes the angle $\delta\theta$ with the previous one, and the length of the rod is exactly $S = N\,\delta S$. Because $\langle\hat{v}_i\cdot\hat{v}_j\rangle = \gamma^{|i-j|}$ with $\gamma = \cos\delta\theta$, the mean squared end-to-end distance is \cite{Rubinstein2003}
\begin{equation}
    \frac{\langle L^2\rangle}{\delta S^2} = N\,\frac{1+\gamma}{1-\gamma} - \frac{2\gamma\,(1-\gamma^N)}{(1-\gamma)^2} ,
    \label{eq:cadeia}
\end{equation}
which gives the estimate $\tau \approx N\,\delta S/\sqrt{\langle L^2\rangle}$, a lower bound of the mean tortuosity since $\langle 1/L\rangle \geq 1/\sqrt{\langle L^2\rangle}$. It agrees with the simulated mean within 0.5\% for $\tau \leq 1.15$ and $5 \leq N \leq 50$, and falls 2 to 4\% below it at $\tau = 1.30$. For the simulations, the mean tortuosity was computed for each $N$ from $2\times10^4$ walks at 90 values of $\delta\theta$ between $0.25^\circ$ and $45^\circ$, and $\delta\theta(\tau, N)$ was obtained by monotone interpolation. Very close to $\tau = 1$ the generator does not reach the prescribed value exactly: in the onset campaign, targets of $\tau - 1 = 2\times10^{-5}$, $5\times10^{-5}$ and $10^{-4}$ gave mean values of $2.4\times10^{-5}$, (3.8--4.0)$\times10^{-5}$ and (7.5--7.7)$\times10^{-5}$; the analysis always uses the measured mean tortuosity.

\begin{figure}[tbp]
    \centering
    \includegraphics[width=\columnwidth]{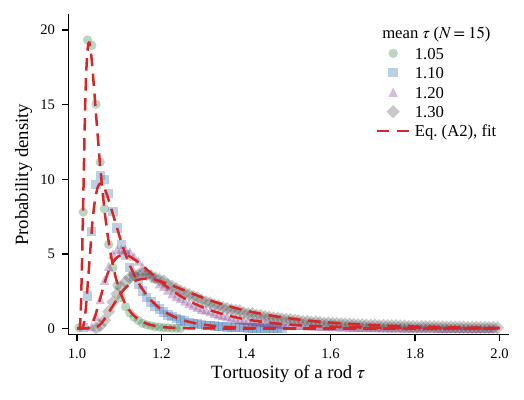}
    \caption{Probability density of the tortuosity of individual rods generated for mean values of 1.05, 1.10, 1.20 and 1.30 (symbols; $N = 15$, $2\times10^5$ rods each; 0.2 and 2\% of the rods of means 1.20 and 1.30 lie beyond $\tau = 2$). Red dashed lines: Eq.~\eqref{eq:flexao_fraca}, with $\kappa$ fitted to each curve.}
    \label{fig:calibracao}
\end{figure}

Around its mean, the tortuosity of single rods closely follows the distribution of a weakly bent semiflexible chain (Fig.~\ref{fig:calibracao}). For small $\delta\theta$ the walk is a discrete semiflexible chain with persistence length $\ell_p \approx \delta S/(1 - \gamma)$, and a weakly bent rod has $\tau - 1 \approx 1 - L/S$. In this limit, the distribution of $1 - L/S$ obtained by Wilhelm and Frey \cite{Wilhelm1996} gives
\begin{equation}
    P(\tau) = 2\kappa\pi^2 \sum_{k=1}^{\infty} (-1)^{k+1} k^2\, e^{-\kappa\pi^2 k^2 (\tau - 1)} ,
    \label{eq:flexao_fraca}
\end{equation}
where $\kappa = \ell_p/S$, so that $\langle\tau\rangle - 1 = 1/(6\kappa)$; equivalently, $\tau - 1$ is distributed as $2K^2/(\pi^2\kappa)$, with $K$ following the Kolmogorov distribution. With $\kappa$ fitted to each curve by maximum likelihood, Eq.~\eqref{eq:flexao_fraca} reproduces the four distributions of Fig.~\ref{fig:calibracao}, with the largest difference between 6 and 12\% of the peak height, and the fitted values give $\kappa(\langle\tau\rangle - 1)$ = 0.163 to 0.171, close to 1/6. It underestimates the tail of the most tortuous rods, which bend beyond the weakly bending regime: for $\langle\tau\rangle = 1.30$, 2.0\% of the rods lie beyond $\tau = 2$, against 0.8\% from Eq.~\eqref{eq:flexao_fraca}.

\bibliography{refs}

\end{document}